\documentclass[11pt]{article}
\usepackage[letterpaper,margin=1in]{geometry}
\usepackage[T1]{fontenc}
\usepackage{lmodern,amsmath,amssymb,tabularx,booktabs,microtype}
\usepackage{tikz,float,needspace}
\usepackage[authoryear,round]{natbib}
\usepackage[hidelinks]{hyperref}
\newcommand{\E}{\mathbb E}
\newcommand{\Var}{\operatorname{Var}}

\title{Cross-fitting for adjusted group comparisons in surveys with one sampled cluster per stratum}
\author{M.\ Ehsan Karim\\[4pt]
{\small School of Population and Public Health, University of British Columbia}\\
{\small Centre for Advancing Health Outcomes, St.\ Paul's Hospital}\\
{\small Vancouver, British Columbia, Canada}\\
{\small \href{mailto:ehsan.karim@ubc.ca}{ehsan.karim@ubc.ca}\quad
\href{https://orcid.org/0000-0002-0346-2871}{ORCID 0000-0002-0346-2871}}}
\hypersetup{
  pdftitle={Cross-fitting for adjusted group comparisons in surveys with one sampled cluster per stratum},
  pdfauthor={M. Ehsan Karim}
}
\date{}
\newcommand{\tablerows}[1]{\csname @@input\endcsname #1.tex }
\begin{document}
\maketitle
\begin{abstract}
Holding out the only sampled cluster in a stratum leaves no one from that stratum to train the outcome and exposure models. The 2015--2018 National Health and Nutrition Examination Survey in the United States had 56 such strata. We bound the error that cross-fitting introduces when both models must learn from other strata. Under our design and learning conditions, this error is negligible on the standard-error scale.

With known inclusion weights, we estimate variance from differences in weighted contributions within fixed pairs of independent blocks. The census target averages a score over the realized population, using the pooled regressions and a residual correction. The model target averages the census target across populations with the same blocks and sizes. For both targets, we give conditions for at least nominal coverage in the limit as the number of blocks grows. Additional conditions allow one targeting update across folds to preserve the estimate and standard error to first order. In a heterogeneous 60-block simulation, normal intervals covered the model target in 93.95\% of samples. With a finite-sample $t$ critical value, 3,795 of 4,000 intervals covered the model target and 3,860 covered the census target.

Using the released variance units, we compared obesity prevalence by reported weekday sleep among 10,393 adults aged 20 or older with measured body mass index and no known pregnancy. Standardized prevalence was 2.80 percentage points higher for under seven hours versus at least seven (nominal 95\% interval, $-0.60$ to $+6.20$ points). The model target fixes each original block's population count of eligible adults with both measurements. The ideal coverage bound carries over if masking and final weight adjustments together change the estimate negligibly relative to its standard error and the estimated variance negligibly relative to the variance. The public files cannot verify this condition.
\end{abstract}

\Needspace{6\baselineskip}
\section*{Statement of Significance}

An analyst using a public survey file needs to know which people were sampled together. The National Health and Nutrition Examination Survey selected one area from each of 56 groups of areas, called strata. Holding out a stratum's only sampled area means predicting for its residents using respondents from other strata. The public files give pairs of masked units. We trained each model on one unit from every pair and predicted obesity for respondents in the opposite units.

The original areas serve two purposes. Keeping each area together separates training observations from the people for whom predictions are made. Pairing independent blocks in advance supplies a way to estimate uncertainty. We give conditions under which the resulting interval attains at least its nominal coverage in the limit. Public labels can split an original area between training and prediction groups. They can also change which people contribute to each side of a variance pair. In our simulation, regrouping the same people lowered the estimated variance on average even with their predictions held fixed. The public files cannot tell us how much masking and weight adjustments changed the survey interval.

\section{Introduction}\label{sec:intro}

\emph{Predicting for a stratum left out of training.} The 2015--2018 US National Health and Nutrition Examination Survey (NHANES) drew one noncertainty primary sampling unit (PSU) from each of 56 minor strata and included four certainty PSUs \citep{chen}. Holding out the only sampled PSU leaves no observations from its stratum for training. In our covariate-adjusted comparison of obesity prevalence across weekday sleep groups, the models for obesity and for short sleep must then learn from respondents in other strata. Supplementary Figure~S1 shows how a second sampled PSU could supply training observations from the held-out stratum. A single cross-section of the US Current Population Survey (CPS) poses the same prediction problem because it selects one PSU per non-self-representing stratum \citep{cps}. How does having to predict across strata affect an adjusted comparison and its confidence interval?

In cross-fitting, a fold is the group held out together for prediction. With independent, identically distributed observations, each fold uses a model trained on other observations from the same population. Consider the score, the quantity averaged to estimate the adjusted comparison. Under the common population law, regression error has no first-order effect on the expected score for each fold \citep{dml}. When folds contain different sets of whole strata, their mean scores can respond differently to the same error, even when sampling is independent across strata.

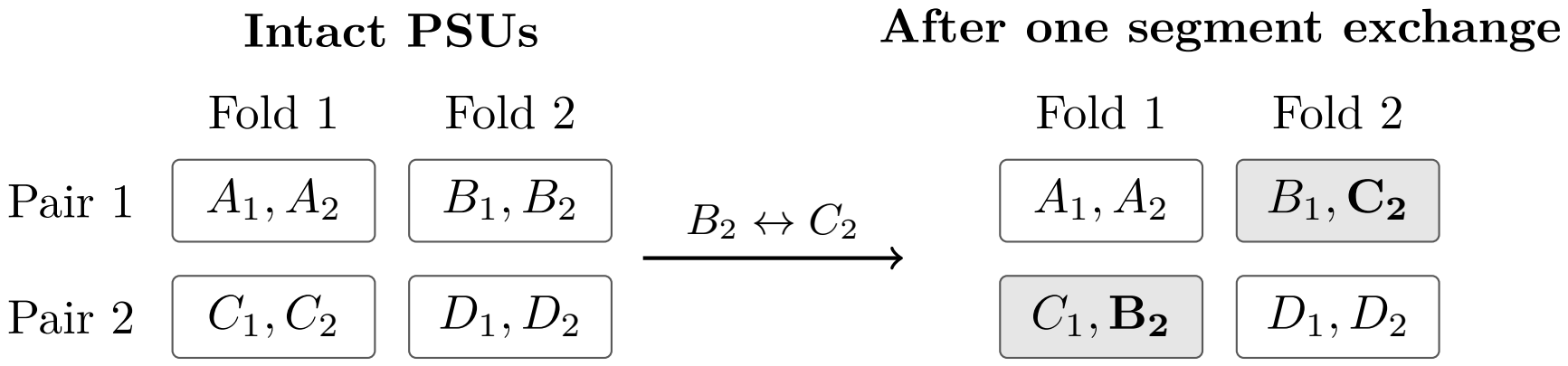
\begin{figure}[H]
\centering
\begin{tikzpicture}[x=1cm,y=1cm,font=\small,
unit/.style={draw=black!65,rounded corners=1.5pt,minimum width=1.48cm,minimum height=.60cm},
changed/.style={unit,fill=black!10}]
\foreach \x/\label in {1.2/Fold 1,2.93/Fold 2,7.25/Fold 1,8.98/Fold 2} {
  \node at (\x,.65) {\label};
}
\node[font=\bfseries\small] at (2.06,1.25) {Intact PSUs};
\node[font=\bfseries\small] at (8.12,1.25) {After one segment exchange};
\node[anchor=east] at (.32,0) {Pair 1};
\node[anchor=east] at (.32,-.85) {Pair 2};
\node[unit] at (1.2,0) {$A_1,A_2$};
\node[unit] at (2.93,0) {$B_1,B_2$};
\node[unit] at (1.2,-.85) {$C_1,C_2$};
\node[unit] at (2.93,-.85) {$D_1,D_2$};
\draw[->,thick] (3.9,-.42) -- (5.8,-.42) node[midway,above,font=\footnotesize] {$B_2\leftrightarrow C_2$};
\node[unit] at (7.25,0) {$A_1,A_2$};
\node[changed] at (8.98,0) {$B_1,\mathbf{C_2}$};
\node[changed] at (7.25,-.85) {$C_1,\mathbf{B_2}$};
\node[unit] at (8.98,-.85) {$D_1,D_2$};
\end{tikzpicture}
\caption{One draw from each of four true strata, arranged in two variance pairs. Letters identify true PSUs. Each subscript marks a group of people from the same PSU, called a segment in this illustration. Each cell is one variance unit. When Fold~2 is held out in the intact design, the models train on $A$ and $C$ and predict for $B$ and $D$. Neither held-out stratum supplies training observations. After a hypothetical swap, segments of PSUs $B$ and $C$ enter both folds. The analyst still sees two units in each row and computes a squared difference in each pair, now with changed membership.}
\label{fig:folds}
\par\smallskip\begin{minipage}{\linewidth}\small
\textit{Alt text:} Rows are variance pairs and columns are folds. In the intact panel, A and C occupy the left column (training when Fold~2 is held out), and B and D occupy the right column (held out). Each cell contains both segments of one PSU. The arrow swaps the second segment of B in the upper right with the second segment of C in the lower left. B and C then each span both folds.
\end{minipage}
\end{figure}

\emph{How masking can change folds and variance pairs.} The NHANES public files identify 30 variance strata with two masked units each \citep{nhanesI,nhanesJ}. These labels tell us which units to pair for variance estimation \citep{nhanesguide}. They cannot establish that two PSUs were drawn independently from one sampling stratum. A single certainty PSU can contribute people to both units \citep[p.~9]{chen}. In Figure~\ref{fig:folds}, each column shows the units held out together for prediction. Each row pairs two units whose weighted contributions are differenced to estimate variance. Follow segment $B_2$ through the exchange. People from PSU $B$ now appear on both sides of the split. The paired score totals also change membership, even if predictions stay fixed.

\emph{Cross-fitting in earlier survey methods.} \citet{karimold} studied survey-weighted targeted maximum likelihood estimation (TMLE) with cross-fitting by PSU and variance estimation from PSU totals. Its theory uses a with-replacement model for PSU sampling and balances the folds within each sampling stratum. A stratum with only one sampled PSU cannot be split across folds. \citet{karimnew} established finite-population inference under simple random first-stage sampling without replacement. It requires at least two sampled PSUs per stratum in total, allocated equally across folds. With two PSUs and two folds, each fit can train on one PSU and predict for the other. Omitting the first-stage finite-population correction gives conservative inference under that paper's conditions.

\citet{seaman} use cluster cross-fitting and targeting to estimate a mean from probability and nonprobability samples. They discuss the difficulty of sampling few clusters per stratum. In model-assisted survey estimation, \citet[Appendix~B.2]{an} note that holding out whole strata requires predicting for strata absent from training. Whole-stratum splits also appear in experiments with known treatment probabilities \citep{lu}. Our estimator fits the exposure probability as well as the outcome regression.

\emph{Prediction error and coverage of the paired interval.} Section~\ref{sec:learning} bounds the linear error that remains in the adjusted estimate when the fits used across folds differ. We give conditions under which a paired interval has at least nominal coverage for the specified target as the number of independent blocks grows. The theory assumes known inclusion weights and a fixed number of folds. We fix the pairs in advance and difference their weighted contributions, as in collapsed-stratum estimation \citep{rust,wolter}. Additional conditions allow the folds to share a targeting update. We then examine what masking and final weight adjustments mean for the public NHANES interval.

\section{Population, centres and estimator}\label{sec:estimator}

Consider a survey with $H$ independent blocks. A block is a whole minor stratum from which one PSU is drawn, or a certainty PSU selected with probability one and sampled internally. Write $U_b$ for the people in block $b$ and $s_b$ for those sampled. The population sizes $N_b$ are fixed, with total $N$ and shares $\rho_b=N_b/N$. The block populations are generated independently and persons within a block may be arbitrarily dependent. Given the realized population, sampling proceeds independently across blocks. We fix the pairs of true blocks in advance.

In the ideal design, person $i$ has known positive inclusion probability $\pi_i$ and survey weight $w_i=1/\pi_i$. The probability $\pi_i$ accounts for every stage needed to reach that person, given the realized population. The weighted block total is $\widehat T_b(f)=\sum_{i\in s_b}w_if_i$, and the estimated population size is $\widehat N=\sum_b\widehat T_b(1)$.

Let $C$ be covariates, $A$ a binary exposure and $Y\in[0,1]$ an outcome. Let $P_b$ be the expected distribution of a uniformly chosen person from block $b$, averaging over the generation of that block's population. The pooled population law is $P_0=\sum_b\rho_bP_b$. Under $P_0$, define $g_0(c)=P_0(A=1\mid C=c)$ and $Q_0(a,c)=E_0(Y\mid A=a,C=c)$. The propensity $g_0(c)$ is the probability of exposure among people with covariates $c$. The inclusion probability $\pi_i$ is the probability of entering the survey. For candidate regressions $\eta=(Q,g)$ the score is
\begin{align}
 h_g(A,C)&=\frac{A}{g(C)}-\frac{1-A}{1-g(C)},\nonumber\\
 \varphi(O;\eta)&=Q(1,C)-Q(0,C)+h_g(A,C)\{Y-Q(A,C)\}. \label{score}
\end{align}
The score adds a correction to the predicted outcome difference. The signed inverse exposure probability $h_g$ weights the observed outcome minus its prediction. The oracle score uses the true pooled regressions $\eta_0=(Q_0,g_0)$.

\emph{Census target (design centre).} A complete census fixes each person's covariates, exposure, outcome and PSU membership. Let $P_N$ denote the average over these people. The census target $\Psi_N=P_N\varphi(O;\eta_0)$ averages their oracle scores. The score uses the unknown pooled population regressions $Q_0$ and $g_0$, so a census alone need not determine $\Psi_N$. The residual correction in \eqref{score} can have a nonzero census average. In that case $\Psi_N$ differs from the census average of the predicted risk differences. Write $\Var_d$ for variance over new survey draws from this fixed population.

\emph{Model target (model centre).} Keep the blocks, their sizes and their pairs fixed. Generate each block population again under its own law. The mean of $\Psi_N$ across these populations is $\Psi=P_0\{Q_0(1,C)-Q_0(0,C)\}$. It averages the difference in conditional outcome means over the pooled covariate distribution. For the subgroup in Section~\ref{sec:application}, the population count of eligible adults with both measurements stays fixed in each original block.

For census-target coverage, we check each interval against the target of the population that supplied its sample. For model-target coverage, we check the same interval against $\Psi$. Both probabilities average over population generation, survey sampling, fold assignment and any randomness in fitting.

\emph{Folds.} A fold holds out whole blocks in the ideal design and released variance units in the application. Let $\Pi$ denote the random partition into a fixed number $V$ of folds. With the pairs fixed, the fold assignment is independent of population generation, the survey randomizers and the learner's internal randomness.

Rule U draws uniformly from all equal-sized partitions of the blocks. Rule W draws uniformly from all equal-sized partitions of the pairs, keeping both members together. Rule S uses two folds. An independent fair coin for each pair assigns its members to opposite folds. Figure~\ref{fig:folds} illustrates rule S before and after a segment exchange. The primary NHANES analysis used S so each fold included one unit from every released pair. In the sensitivity analysis, W keeps people from the same true PSU together when they belong to the same released pair.

For randomized pairing, condition (V1) requires independent pairing and fold randomizations. Together these randomizations must also be independent of the population, the survey randomizers and the learner's internal randomness. Given the pairing, the results hold along sequences of pairings that satisfy the theorem's assumptions.

\emph{Fitting the regressions.} For each fold $v$, we fit the outcome and exposure models $\widehat\eta_{-v}$ using only the training blocks and independent learner randomness. The theory allows weighted or unweighted fits if they meet the learning conditions for the pooled population regressions. Section~\ref{sec:application} describes how we used the released examination weights in the NHANES example.

\emph{Estimation and variance.} With $v(i)$ the fold of person $i$'s block, the augmented inverse-probability-weighted (AIPW) estimate is $\widehat\psi=\widehat N^{-1}\sum_{i\in s}w_i\widehat\varphi_i$, where $\widehat\varphi_i=\varphi(O_i;\widehat\eta_{-v(i)})$. Thus $w_i$ weights each held-out score, and the sum of the survey weights supplies the denominator. For a pair $p=(j,k)$ of true blocks the variance calculation uses
\begin{equation}
 \widehat z_b=\widehat N^{-1}\sum_{i\in s_b}w_i(\widehat\varphi_i-\widehat\psi),
 \qquad \widehat v=\sum_{p=(j,k)}(\widehat z_j-\widehat z_k)^2. \label{variance}
\end{equation}
Each $\widehat z_b$ is a weighted block total of centred scores divided by the estimated population size. The variance estimate $\widehat v$ adds the squared differences within the pairs. PSU selection has already entered each block total through $w_i$.

\emph{Pooled TMLE.} Pool the held-out predictions from all folds. Regress $Y$ on $A/\widehat g$ and $(1-A)/(1-\widehat g)$ by weighted logistic regression without an intercept. Use the analysis weights and the offset $\operatorname{logit}\widehat Q(A,C)$. Each person contributes predictions from the fit that held out their block. The two coefficients update the predicted log odds in their respective arms. For arm $a$ the increment is $\widehat\epsilon_a/\widehat g_{-v,a}(c)$, with $\widehat g_{-v,1}=\widehat g_{-v}$ and $\widehat g_{-v,0}=1-\widehat g_{-v}$.

The plug-in estimate averages the updated arm difference using the analysis weights. When both score equations are solved, this estimate equals the weighted mean of the updated score. Equation \eqref{variance} then uses that score and its updated centre. Pooling validation losses is established in cross-validated TMLE \citep{zheng}. Here each coefficient is shared across distinct sets of strata.

\section{Inference with whole strata held out}\label{sec:inference}

\subsection{The cost of learning across strata}\label{sec:learning}

A regression error can shift the mean score up in one fold and down in another. Consider one direction of error and let $+a$ and $-a$ be the two fold sensitivities, with population shares included. If the fits used to score folds 1 and 2 have signed errors $x_1$ and $x_2$, the linear change in the pooled mean score is $a(x_1-x_2)$. Take $a=0.3$. If both fits err by $+0.02$, the change is $0.3(0.02-0.02)=0$. If the second fit errs by $+0.01$, it is $0.3(0.02-0.01)=0.003$. These numbers are schematic. An error shared by both fits cancels from the linear term. It can still contribute to other terms in the estimator's error.

For the full score, let $\alpha_b$ be the sensitivity of the mean score in block $b$. The vector $x_v$ contains the errors of the fit used to score fold $v$. Its four components correspond to the two outcome means and the two inverse exposure probabilities. The inner product $\langle\alpha_b,x_v\rangle$ sums the four products and averages over the pooled covariate distribution. If $\rho_b$ is block $b$'s population share, pooled orthogonality gives $\sum_b\rho_b\alpha_b=0$. For two folds, the sum of the weighted sensitivities in one is therefore the negative of the sum in the other. The linear term reduces to
\[
 \left\langle \sum_{b\in\mathrm{fold}\,1}\rho_b\alpha_b,\ x_1-x_2\right\rangle .
\]
Only the difference between fits enters this term (supplement, Lemmas~5--6 and Remark~7). Appendix~S2 measures this disagreement between the two NHANES fits.

For a random partition $\Pi$ of $H$ blocks, define
\[
 \beta_{H,\Pi}^2=\E_\Pi\sum_v\Big\|\sum_{b\in v}\rho_b\alpha_b\Big\|^2 .
\]
The expectation averages over the fold partition. A smaller coefficient means that the weighted sensitivities come closer to cancelling within folds, on average. Write $e_{Q,v}$ and $e_{g,v}$ for the pooled $L^2$ errors of the initial outcome regression and propensity in fold $v$. The outcome error combines both exposure arms. Let $e_H$ be the largest of these errors across folds. Cauchy--Schwarz bounds the linear term by $O_p(\beta_{H,\Pi}e_H)$, allowing each fit to depend on its training blocks.

For rule S, which assigns the members of each pair to opposite folds,
\[
 \beta_{H,\Pi}^2=\tfrac12\sum_{p=(j,k)}\|\rho_j\alpha_j-\rho_k\alpha_k\|^2 .
\]
Partners with similar share-weighted sensitivities reduce this coefficient. Section~\ref{sec:variance} asks whether the resulting bound is small on the standard-error scale. A separate difference between partners, the gap in their expected score totals, governs the excess in the paired variance.

\subsection{Limit and paired variance}\label{sec:variance}

\emph{The census target.} Consider the paired AIPW interval $\widehat\psi\pm z_{1-\gamma/2}\sqrt{\widehat v}$, where $z_{1-\gamma/2}$ is a standard normal quantile. Its first target is $\Psi_N$. The design variance $\sigma_H^2$ of the sum of the linearized oracle block contributions conditions on the realized population. Coverage averages over populations, survey draws, fold assignments and learner randomness (Section~\ref{sec:estimator}).

Corollary~1 in the supplement gives a useful scale for the learning conditions. In its regular case, sampled block weight totals are bounded by a constant times $N/H$. Design variance is bounded below on the $H^{-1}$ scale. Bounded covariate-law divergences then suffice for $\beta_{H,\Pi}=O(H^{-1/2})$ under U, W and S. Consistent fits control the cross-stratum term at this scale. We now state the general conditions, including the product rate.

The result assumes the independent true blocks, known inclusion weights and fold rules of Section~\ref{sec:estimator}. The supplement gives the design, population and fitting assumptions in (D1)--(D3), (M1)--(M2) and (F1)--(F2). In particular, the true and fitted propensities stay away from zero and one. The initial fits are bounded and use only their training data and independent learner randomness. Assume there are nonrandom constants $K_b$, one per block. With probability one, $\Var_d\{\widehat T_b(y)\}\le K_b\sum_{i\in U_b}y_i^2$ holds simultaneously for every block $b$ and all real arrays $y$ on that block. Put $\bar\kappa=\max_b K_b/N$, $\bar\rho=\max_b\rho_b$ and $\nu_H=(\bar\kappa+\bar\rho)^{1/2}$.

Conditions (O1)--(O3) set the scale for design inference. Take a deterministic $s_H>0$ with $s_H/\sigma_H=O_p(1)$. The design variance must be positive with probability tending to one. The conditional Lindeberg condition limits the contribution of unusually large centred oracle totals to that variance. Supplementary Examples~2 and~3 show how rare PSU draws can violate it. We also require $\bar\kappa\to0$.

The learning conditions control three errors on this scale. They bound sampling and census fluctuations of the fitted score, the linear error from learning across strata, and the product of the two regression errors within a fold. In that order, (N1)--(N3) require
\begin{equation}
 \nu_H e_H=o_p(s_H),\qquad
 \beta_{H,\Pi}e_H=o_p(s_H),\qquad
 \max_v(e_{Q,v}e_{g,v})=o_p(s_H). \label{rates}
\end{equation}

We apply the Lindeberg--Feller theorem to the sum of independent oracle block contributions. \citet[pp.~1012--1014]{krewski} take at least two PSU draws per stratum with replacement. When a PSU is drawn again, they take an independent subsample within it. For single-stage sampling without replacement, \citet[Theorem~3, condition~(5)]{bickel} require at least two sampled units per stratum.

Under these conditions $(\widehat\psi-\Psi_N)/\sigma_H$ converges in distribution to a standard normal (Theorem~1(ii)). For the paired interval, take an even number of blocks and fix the pairs as in (V1). Theorem~1(iii) gives, for every $\varepsilon>0$,
\[
  \Pr\{\widehat v\ge (1-\varepsilon)\sigma_H^2\}\longrightarrow1 .
\]
As $H\to\infty$, the lower limit of the probability that the interval covers $\Psi_N$ is at least $1-\gamma$. This bound allows partners to differ in size and in their expected contributions. For this lower bound, the proof removes the components of the pair differences explained by those two imbalances.

\emph{Sufficient conditions for coverage to converge to the nominal level.} Suppose partner population shares become close, so $\max_{p=(j,k)}|\rho_j-\rho_k|\to0$ as in (V2). Write $\mu_b=N^{-1}\sum_{i\in U_b}\{\varphi(O_i;\eta_0)-\Psi_N\}$ for the expected contribution of block $b$ given the realized population. Theorem~1(iv) gives
\[
 \frac{\widehat v}{\sigma_H^2+M_H^2}\ \longrightarrow_p\ 1,\qquad
 M_H^2=\sum_{p=(j,k)}(\mu_j-\mu_k)^2 .
\]
Here $M_H^2$ is the excess from differences in expected contributions within pairs, the classical bias of stratum collapsing at fixed scores \citep{rust,wolter}. If $M_H^2/\sigma_H^2\to_p0$ as well, coverage of $\Psi_N$ tends to $1-\gamma$. Conservative inference with fitted adjustments also occurs in matched-pair randomized experiments \citep{lu}, where treatment probabilities are known.

\emph{The model target.} The same paired AIPW interval can cover $\Psi$, the standardized association under the pooled population law. Here the blocks, their sizes and their pairs stay fixed. Generating new populations adds a source of variation to survey sampling. With $D^\Psi_i=\varphi(O_i;\eta_0)-\Psi$ and $T_b$ the census total, the oracle variance is
\[
 \tau_H^2=N^{-2}\sum_b\left[\E\{\Var_d(\widehat T_b(D^\Psi))\}
                               +\Var\{T_b(D^\Psi)\}\right].
\]
The first term averages design variance over generated populations. The second measures how the census totals vary across those populations. When partners have equal population shares, $M_H^2$ includes this population-generation variance on average. The remainder is the sum of squared gaps between partners' expected contributions under the model (supplement, immediately after Lemma~S). With unequal partner shares the variance ratio need not converge to one (Supplementary Example~4).

Lemma~S, the model-centre lemma, gives the coverage bound for $\Psi$ in part (iv). Keep the standing design, population and fitting assumptions, (V1) and $\bar\kappa\to0$. Use the positive joint scale $\tau_H$ and the Lindeberg condition (S1) under population generation and survey sampling. The learning conditions \hyperref[rates]{(N1)--(N3)} now use $s_H=O(\tau_H)$. With (V2), coverage tends to $1-\gamma$ if the squared gaps between partners' joint expected contributions sum to $o(\tau_H^2)$.

The model-centred interval holds block sizes fixed. For a target that allows those sizes to vary, changes in stratum composition can add variance \citep[Section~2.1, eq.~(2.3), and Section~4.1.1]{gk}. A certainty PSU can contribute population variation even when everyone in it is observed \citep[Example~5.7-2]{kg}. Differencing two parts of that PSU can cancel their shared contribution.

\subsection{Pooled targeting and domains}\label{sec:targeting}

\emph{Pooled targeting.} How does the interval change when we replace AIPW with TMLE? The update uses all folds to fit one coefficient per exposure arm. Write $\widehat\psi^{*}$ and $\widehat v^{*}$ for the updated estimate and paired variance. The interval now uses $\widehat\psi^{*}\pm z_{1-\gamma/2}\sqrt{\widehat v^{*}}$.

Proposition~1 assumes that the initial outcome fits lie in $[q,1-q]$ for a fixed $0<q<1/2$ (F3). It also requires $\nu_H\to0$ and $\max_v e_{Q,v}+\beta_{H,\Pi}\max_v e_{g,v}=o_p(1)$. In addition to \hyperref[rates]{(N1) and (N2)}, Corollary~2 uses the sufficient rates (N4) and (N5), respectively,
\[
 \bar\kappa+\bar\rho=o(s_H),\qquad
 (\max_v e_{Q,v})(\max_v e_{g,v})=o_p(s_H).
\]

The maximum outcome and propensity errors may occur in different folds. For example, an outcome error confined to one fold and a propensity error confined to the other give zero products within folds. A shared update can still shift the estimate by order $H^{-1/2}$. Condition (N5) controls errors across those folds and implies \hyperref[rates]{(N3)}.

Under these conditions, targeting changes both the point estimate and its paired standard error by $o_p(s_H)$. For $\Psi_N$, apply Theorem~1 with the design scale in Section~\ref{sec:variance}. For $\Psi$, apply Lemma~S(iv) with its joint scale. TMLE inherits the corresponding coverage bound. The requirement $\nu_H\to0$ forces every block's population share to vanish, which implies (V2). This restriction concerns the largest block's share of all people. The fraction of PSUs sampled within a noncertainty stratum may stay fixed, as in our one-of-five simulation. Supplementary Remark~10 explains the role of block size in pooled targeting. The AIPW lower bound permits a block to retain a positive share if its own conditions hold. If $M_H^2/\sigma_H^2\to_p0$ as well under the TMLE conditions, census-target coverage tends to the nominal level.

\emph{Domains.} Assume each person's own block record determines domain membership before the survey draw. A true block can contain domain members even if none enter the sample. Fit the regressions on sampled domain members in the training blocks. Use domain members for the weighted estimates and the ratio denominator. In \eqref{variance}, retain every original pair and give a block with zero sampled members a zero contribution.

Corollary~3(a) conditions on a vector of true-block population counts that occurs with positive probability. Each true block must contain at least one domain member. Given those counts, block independence and the inclusion weights carry over. Define the pooled regressions and the target within this domain, and check the conditions for the chosen estimator under that conditional law. Corollary~3(b) also gives a coverage bound averaged over counts for the design centre belonging to each realized count vector. Its conditions require Theorem~1(iii) to hold along every sequence of count vectors in sets whose probability tends to one.

For a model-centred TMLE interval in a domain, apply Lemma~S(iv) and Corollary~2 under this conditional law. Section~\ref{sec:application} uses this result for eligible NHANES adults with reported weekday sleep and measured body mass index. Table~\ref{tab:theory} brings together the conditions for each step.

\begin{table}[H]
\centering
\caption{From cross-fitted estimates to paired intervals.}\label{tab:theory}

\begingroup\small\renewcommand{\arraystretch}{1.2}\setlength{\tabcolsep}{4.5pt}
\begin{tabularx}{\linewidth}{@{}>{\raggedright\arraybackslash}p{.22\linewidth}>{\raggedright\arraybackslash}X>{\raggedright\arraybackslash}p{.20\linewidth}@{}}
\toprule
\textbf{Reader's question} & \textbf{What the result establishes} & \textbf{Appendix result} \\
\midrule
When can we learn from other strata? & Differences between fold-specific fits can leave a linear error. The learning conditions control this error, sampling and census fluctuations, and the within-fold product of model errors. Under these conditions fitted AIPW agrees with the oracle to first order. & Lemmas~3--7, Theorem~1(ii)\newline (N1)--(N3) \\
\addlinespace[4pt]
How often does the interval cover the census target? & Fix the pairs of independent blocks in advance. Under the theorem's conditions, a nominal 95\% interval has a lower limit of coverage of at least 95\%. Coverage tends to 95\% if partner shares become close and squared gaps in expected contributions sum to a negligible fraction of design variance. & Theorem~1(iii--iv)\newline (V1), (V2) \\
\addlinespace[4pt]
What if the population itself could change? & At fixed block sizes, uncertainty about the model target includes population generation and survey sampling. Under the joint tail and learning conditions, the same interval gives at least nominal asymptotic coverage for the standardized association. & Lemma~S(iii--iv)\newline (S1), (N1)--(N3) \\
\addlinespace[4pt]
What changes after pooled targeting? & Initial outcome predictions must stay away from zero and one. Additional size and learning conditions apply. The shared update then changes the estimate and its paired standard error by negligible fractions of a standard error. TMLE inherits the applicable AIPW interval. & Proposition~1, Corollary~2\newline (F3), (N4)--(N5) \\
\addlinespace[4pt]
How does the interval apply to a subgroup? & Each person's own block record must determine membership before sampling. In NHANES, condition on the positive population counts of eligible adults with both measurements in each true block. Check the assumptions within that subgroup. Keep every pair, assigning a zero total to a block with no sampled members. & Corollary~3(a), Lemma~S(iv), Corollary~2 \\
\bottomrule\end{tabularx}\endgroup

\smallskip

\par\small\raggedright AIPW denotes augmented inverse-probability weighting. The oracle uses the true pooled outcome regression and propensity. Section~\ref{sec:public} gives the additional conditions for using masked units and final survey weights in the NHANES example.
\end{table}

\section{Simulation under fine stratification}\label{sec:simulation}

\emph{Populations and samples.} Within each scenario we fixed the number of blocks (30 or 60), their types and their variance pairs. Each block contained 20,000 people. Noncertainty strata contained five PSUs of fixed, unequal sizes. Two of 30 or four of 60 blocks were certainty PSUs. For each new population we generated the covariates, exposure and outcome for every person. We also drew new latent normal effects shared by people in the same PSU. The baseline pooled regressions had main-effects logistic forms. In A the regressions were the same across blocks. In B, we varied the exposure probability and the two joint exposure--outcome probabilities across four block types. At each covariate value, the shifts in each probability averaged to zero when weighted by the types' population shares. This preserved the baseline pooled regressions.

We drew four survey samples from each population. Each draw selected one PSU per noncertainty stratum with probability proportional to size and included every certainty PSU. Within each selected PSU the baseline design sampled 22 people from each of eight age-by-group cells. This gave 176 people per block with known inclusion weights. For each sample we drew a new two-fold partition, splitting every pair (rule S). The training library combined main-effects logistic regression, a generalized additive model and elastic-net regression. We refitted the outcome and exposure models with training-fold survey weights and pooled the targeting update across folds.

\emph{Two targets for the same interval.} Within a simulation we know the pooled regressions. We could therefore average the oracle score over each census to obtain $\Psi_N$, including its residual correction. All four samples from that population shared this target. We computed the fixed model target $\Psi$ by integrating the conditional risk difference over the pooled covariate distribution. It was about five percentage points in both baselines. We scored each interval twice, once against its own population's $\Psi_N$ and once against $\Psi$.

We compared the oracle, AIPW and pooled TMLE. The oracle uses the true regressions but still estimates the contrast from the survey sample. Table~\ref{tab:baseline} gives the oracle and TMLE results. The $z$ interval uses the normal critical value in Section~\ref{sec:inference}. The $t$ interval uses the same estimate and standard error with 15 or 30 degrees of freedom, one per pair. The wider interval inherits the asymptotic lower bound. The choice of degrees of freedom is a finite-sample calibration.

\begin{table}[!htb]
\centering
\caption{Coverage of nominal 95\% intervals in scenarios A and B. The model target $\Psi$ is fixed across populations. The last column checks the same TMLE $t$ interval against the census target $\Psi_N$ of the population sampled. MCSE is the Monte Carlo standard error of model-target TMLE $t$ coverage, calculated across populations.}
\label{tab:baseline}
\small
\begin{tabular}{lrrrrrrr}
\toprule
 & & & \multicolumn{4}{c}{Model target} & Census target\\
\cmidrule(lr){4-7}
Scenario & Blocks & Samples & Oracle $t$ & TMLE $z$ & TMLE $t$ & MCSE & TMLE $t$\\
\midrule
\tablerows{baseline-rows}
\bottomrule
\end{tabular}
\end{table}

\emph{Baseline coverage.} In each baseline we generated 500 populations at 30 blocks and 1,000 at 60 blocks. The four-sample coverage proportion in each population supplied one observation for the Monte Carlo standard error. We used this standard error to calculate the Wilson limits for coverage (Appendix~S1).

At 60 blocks, normal TMLE intervals covered the model target $\Psi$ in 94.25\% of samples in A and 93.95\% in B. Using $t_{30}$ with the same estimates and standard errors raised coverage to 3,812 of 4,000 (95.30\%) and 3,795 of 4,000 (94.875\%), respectively. The corresponding Monte Carlo limits for $t$ coverage were 94.60\% to 95.91\% and 94.13\% to 95.53\%. Those same $t$ intervals covered the census target $\Psi_N$ in 3,825 and 3,860 of the 4,000 samples. Mean estimated variance divided by mean squared error about $\Psi$ was 1.029 in A and 0.993 in B. In B the ratio was 1.162 when the error was measured about $\Psi_N$ (Appendix~S1).

\emph{Learning across strata and pooled targeting.} In B at 60 blocks, $\beta_{H,\Pi}$ was 0.01636 for two split-pair folds and 0.00354 for five whole-pair folds. On the 1,000 draws with both fits, their root mean squared differences from the oracle were 0.184 and 0.092 TMLE standard errors, respectively. The fold coefficient multiplies the regression error in Section~\ref{sec:learning}. The comparison changes both the allocation and the number of folds, so it cannot rank fold rules for NHANES.

On each draw we divided the two-fold TMLE's difference from the sample oracle by its estimated standard error. In A and B, respectively, the root mean squared differences fell from 0.240 and 0.259 at 30 blocks to 0.172 and 0.186 at 60. With the same initial fits, the median absolute TMLE--AIPW differences at 60 blocks were 0.0033 and 0.0036 standard errors. The largest differences across the 4,000 draws per setting were 0.154 and 0.361.

\emph{Departures from the baselines.} In C, within-PSU sampling depended on the outcome. Under outcome-dependent sampling, unweighted training can estimate regressions that differ from the pooled population regressions. We divided each TMLE-minus-oracle difference by that fit's estimated standard error. From 30 to 60 blocks, the root mean squared difference fell from 0.226 to 0.177 and the mean signed difference fell from $+0.080$ to $+0.061$. At each size, all 1,000 unweighted fits had an absolute targeting coefficient above the propensity truncation level of 0.05 in at least one arm (supplement, Proposition~1(a)).

We also changed the labels of the certainty PSUs while keeping the sampled people and weights fixed. Each released unit in a certainty pair received half the people sampled from each PSU. At 60 blocks, refitting on these labels reduced mean estimated TMLE variance by $1.02\times10^{-5}$ (MCSE $1.29\times10^{-6}$). This was 2.17\% of the intact mean for the 1,000 matched draws. With four times the shared contrast variance in certainty PSUs, the reduction was $3.51\times10^{-5}$ (MCSE $2.46\times10^{-6}$), or 7.06\% of its matched intact mean.

In the stress scenarios the working regressions missed an interaction and curvature. The weighted TMLE bias relative to $\Psi$ was 0.78 percentage points in stress-A at both sizes, or 0.28 and 0.42 Monte Carlo standard deviations at 30 and 60 blocks, respectively. In stress-B the bias was 0.64 points at 60 blocks. At that size, the TMLE $t$ interval covered $\Psi$ in 94.5\% of samples in stress-A and 93.6\% in stress-B, with Monte Carlo standard errors of 0.71 and 0.79 percentage points, respectively.

The simulation used equal-sized blocks, known inclusion weights and full survey samples. It did not assess finite-sample coverage in a measured subgroup with adjusted weights. Section~\ref{sec:application} applies the method to a measured subgroup using masked units and final examination weights.

\section{A worked example of cross-fitting in NHANES}\label{sec:application}

We use the estimator and paired interval from Section~\ref{sec:inference} to compare standardized obesity prevalence by reported weekday sleep. This cross-sectional example uses the 2015--2016 and 2017--2018 public NHANES files \citep{nhanesI,nhanesJ}.

NHANES sampled the US civilian, noninstitutionalized population \citep{chen}. Of 18,248 examined people, 10,614 were aged 20 years or older and were not known to be pregnant. Of these eligible adults, 10,393 had both a reported weekday or workday sleep period and a measured body mass index (BMI). They accounted for 98.3\% of the examination weight of eligible examined adults. The unweighted all-age examination response rates were 58.7\% and 48.8\% in the two cycles, respectively (Appendix~S2).

NHANES derived the usual weekday or workday sleep period from reported sleep and wake times and rounded it to half hours. Short sleep therefore corresponds to a released value of 6.5 hours or less on \texttt{SLD012}. The reference group reported seven hours or longer. The measure excludes naps and can include time awake during the main sleep period. The timing questions changed between cycles \citep{sleep}. Short sleep accounted for 22.3\% of the analysed weight. We defined obesity as a measured BMI of at least 30~kg/m$^2$.

We standardized obesity prevalence in both sleep groups to the covariate distribution of eligible adults with both measurements. We adjusted for age, sex, race and Hispanic origin, education, family income-to-poverty ratio and its availability, survey cycle, smoking, marital or partner status and recreational physical activity.

We pooled the cycles using half the final two-year examination weight (\texttt{WTMEC2YR}). We kept the full examination design for domain variance estimation \citep[Section~3.2.3.1, p.~32]{nhanesguide}. Within each of the 30 released variance strata we assigned the two masked units to opposite folds. We normalized the examination weights within each training fold when fitting the regressions (Appendix~S2). We used the analysis weights for the pooled targeting update, the average prevalence difference and the unit totals for the paired variance.

The training library comprised main-effects logistic regression, a generalized additive model and elastic-net regression, each fitted without explicit interactions. The stress scenarios in Section~\ref{sec:simulation} show how omitted structure can bias the contrast. We set propensity bounds of 0.05 and 0.95 and initial outcome bounds of 0.001 and 0.999. All held-out predictions fell within these bounds. Both targeting equations were solved.

\emph{Estimate and interval.} Examination-weighted obesity prevalence was 44.10\% among adults reporting under seven hours and 40.20\% among those reporting at least seven, a difference of 3.90 percentage points. After standardization to the same covariate distribution, prevalences were 43.40\% and 40.60\%, a difference of 2.80 points (SE 1.66). AIPW and TMLE agreed to two decimal places in percentage points. The nominal 95\% $t_{30}$ interval ranged from 0.60 points lower to 6.20 points higher. This model target fixes the population count of eligible adults with both measurements in each original block. Covariates, sleep and BMI can change across generated populations. Sampled counts can also vary across survey draws. Under the ideal design and learning conditions, the coverage bound carries over if masking and final weight adjustments together have negligible effects on the contrast relative to its standard error and on estimated variance relative to the variance (Section~\ref{sec:public}).

We made no separate weight adjustment for missing sleep or BMI. Extending the contrast to all eligible adults requires assumptions about measurement availability and the association among adults missing either measurement. Appendix~S2 compares obesity by sleep-reporting status among adults with measured BMI, including 64 who lacked sleep data.

\emph{Comparison with an earlier analysis.} In NHANES 2007--2018, \citet[\S6, Table~3]{karimold} used cross-fitted TMLE to estimate an adjusted difference of 3.6 percentage points (95\% CI, $2.0$ to $5.1$) for under seven hours compared with seven to nine hours. The earlier analysis included both cycles used here, pooled 40 imputations of missing covariates and excluded adults reporting more than nine hours. It also spanned a change in sleep measurement. NHANES introduced the sleep and wake time questions in 2015--2016 \citep{sleep}.

\emph{Sensitivity to analysis choices.} Unweighted training gave $+2.82$ percentage points. Holding out five groups of whole variance strata gave $+3.08$ points. Twenty further draws of the original fold rule gave estimates from $+2.06$ to $+3.25$ points (median $+2.80$, SD 0.33). Adding a survey-weighted random forest to both regression libraries on the original folds gave $+2.56$ points (SE 1.70, nominal 95\% $t_{30}$ interval $-0.91$ to $+6.02$). Both the primary and forest intervals include zero. Appendix~S2 reports the other sensitivities.

\subsection{What the released design supports}\label{sec:public}

\emph{Inference within the measured domain.} Corollary~3(a) requires a subgroup defined before the survey draw. We assume each person's own block record determines eligibility and whether sleep and BMI would both be available if sampled. We condition on a possible vector of population counts of these adults, with at least one in each original block. Given these counts, the blocks must be independent and the ideal pairs fixed in advance. If the counts change, the model target itself can change. The conditional variance holds the counts fixed. The corollary gives no bound on the variance of the model target across count vectors relative to that conditional variance (supplement, Remark~12).

Lemma~S(iv) and Corollary~2 give the ideal interval's asymptotic coverage bound under the model-target and targeting conditions. These include exposure overlap, control of large block contributions and the learning rates in Sections~\ref{sec:variance}--\ref{sec:targeting}. For the finite-sample interval we used $t_{30}$. All 60 released units and all 30 strata contribute observations to the domain, giving 30 nominal degrees of freedom under the usual units-minus-strata convention \citep[Section~3.2.3.2, pp.~32--33]{nhanesguide}.

\emph{Masked units.} The public file identifies pairs of masked variance units. NCHS reports that variance estimates based on these units closely approximate those based on the original PSUs. A variance stratum can also contain three original PSUs \citep[p.~9]{chen}. Here the released units also determine which observations train each model. The file does not identify the original blocks or establish whether their pairs were fixed before selection. If one true PSU contributes people to both folds, the training and held-out observations can be correlated. This can change the fitted predictions. Regrouping people can also change the variance with predictions held fixed (Figure~\ref{fig:folds} and Supplementary Figure~S2). For example, when two units share a PSU-level outcome component, their difference can cancel variation that matters for $\Psi$.

For the 2003--2004 NHANES release, \citet[Table~1]{park} compared masked and original standard errors across 701 characteristics. The ratio averaged 0.994 and ranged from 0.672 to 1.524. For the 44 characteristics with design effects above five, the mean ratio was 0.923.

\emph{Final examination weights.} The ideal analysis uses known inverse inclusion probabilities. The released examination weights include adjustments for nonresponse and calibration to population totals \citep{chen}. We used the supplied weights as fixed inputs. An adjustment estimated using people in both folds can affect both sets of fitted regressions. Its variability across repeated surveys can also affect uncertainty in the contrast. The release does not establish how much nonresponse bias remains.

\emph{A sufficient condition for the public interval.} Consider the ideal analysis of the same domain using true blocks and known inclusion weights. Conditional on the true-block counts, suppose masking and weight adjustments together change the point estimate by an amount negligible relative to its standard error, $o_p(\tau_H)$. Suppose their combined effect on the estimated variance is negligible relative to the variance, $o_p(\tau_H^2)$. Here $\tau_H^2$ includes both population generation and survey sampling. Under the ideal design and learning conditions, the public interval then inherits the asymptotic coverage bound for the model target. Checking these differences would require the true block memberships and information to reconstruct the weight adjustments across survey draws.

\subsection{A synthetic segment-swapping experiment}\label{sec:swapping}

\citet{park08} describes segment swapping for the 2003--2004 NHANES release. Park studied swap rates of 4\%, 8\% and 12\% using a modified 1993 National Health Interview Survey sample. The 2015--2018 public files give neither the exchange rate nor the frequency of splits across folds. We therefore study an imposed exchange mechanism.

We drew one sample from each of 400 new populations in the heterogeneous 60-block design of Section~\ref{sec:simulation}. Within each sampled PSU we randomly formed 20 synthetic segments of similar size. We kept the people and their known weights fixed. Starting from the intact release, we exchanged 5\%, 10\% or 20\% of the segments between units in opposite folds and different variance strata. We first recomputed the paired variance with each person's original targeted score. We then refitted the regressions and repeated the targeting update on the released folds.

Mean estimated variance fell by 3.8\%, 6.6\% and 10.4\% at the three exchange rates. At 20\%, regrouping the original scores reduced mean variance by 9.80\% of its intact value (Monte Carlo SE 0.86\%). Refitting reduced it by a further 0.59\% (Monte Carlo SE 0.19\%). Mean estimated variance divided by empirical variance fell from 0.982 to 0.893. The point estimate changed by $-0.011$ percentage points on average, with a root mean squared change of 0.357 points.

At 20\% exchange, each release covered the model target in 373 of 400 samples (93.25\%), with 369 covered under both. Four intervals lost coverage and four gained it. Combining the swapped widths with the intact estimates gave 368 covered intervals and reproduced all four losses. Three gains required the refitted estimate to move toward the target. The paired coverage difference was 0.00 percentage points (Monte Carlo SE 0.71, approximate 95\% Monte Carlo interval $-1.39$ to $+1.39$ points). The logistic comparator gave a similar variance reduction (10.3\%). Appendix~S3 illustrates the fixed-score calculation in Figure~S2 and reports the paired check and results for all rates in Tables~S3 and~S4.

\section{Discussion}\label{sec:discussion}

\emph{Learning across strata and interval coverage.} When one PSU represents an entire stratum, every held-out prediction uses relationships learned elsewhere. The linear effect of a regression error on the estimate depends on which strata the model predicts. When the fits are similar, much of the linear error can cancel across strata (Section~\ref{sec:learning}). We estimate variance by differencing the weighted contributions of independent blocks paired in advance. With known inclusion weights and the conditions of Sections~\ref{sec:variance}--\ref{sec:targeting}, the paired interval has at least nominal coverage in the limit for its specified target.

In the heterogeneous simulation, the same intervals covered the realized population's census target more often than the model target. Equal block sizes help explain the difference. On average the oracle paired variance includes variation across generated populations even when coverage is scored against each population's own target. Bias persisted in the stress scenarios when the fitted regressions missed an interaction and curvature.

\emph{Interpreting the NHANES interval.} Among eligible NHANES adults with reported sleep and measured BMI, standardized obesity prevalence was 2.80 percentage points higher for those reporting under seven hours of weekday sleep than for those reporting at least seven (nominal 95\% interval, $-0.60$ to $+6.20$ points). This is a cross-sectional association. The model target fixes the population count of these adults in each original block. Extending the comparison to adults missing either measurement requires assumptions about the missing data. Estimating the effect of changing sleep duration would require a specified intervention and further causal assumptions.

AIPW and TMLE used the same initial held-out predictions and agreed to two decimal places in percentage points. Errors in those predictions can carry through to both estimates.

The public labels do not show whether training and prediction kept each original PSU intact. In the synthetic exchanges, moving just the original scores between variance units reduced estimated variance on average. This matters even for an analyst who expects little change in point estimates from masking. For NHANES, evaluating the public interval would require the original block memberships and information about how the weights were adjusted across survey draws (Section~\ref{sec:public}).

\emph{Applying the method to other surveys.} A single cross-section of the Current Population Survey (CPS) poses the same prediction problem. The CPS selects one PSU per non-self-representing stratum and includes self-representing PSUs with certainty \citep{cps}. To apply the result directly, an analyst would keep each true block in one fold, justify block independence and fix the variance pairs in advance. The result also requires known inclusion weights and the learning and tail conditions for the chosen target. The CPS Annual Social and Economic Supplement provides replicate weights for estimating standard errors \citep{cpsasec}. Analysts using those weights would still need design information to justify the folds and pairs and to assess any masking or weight adjustments as in Section~\ref{sec:public}.

\section*{Supplementary material}
The supplementary appendix contains the formal results and proofs, additional simulation results, NHANES diagnostics and sensitivity analyses, and a guide to the companion code and results.

\section*{Data and code availability}
NHANES public-use data and documentation for
\href{https://wwwn.cdc.gov/nchs/nhanes/continuousnhanes/default.aspx?BeginYear=2015}{2015--2016} and
\href{https://wwwn.cdc.gov/nchs/nhanes/continuousnhanes/default.aspx?BeginYear=2017}{2017--2018}
are available from the National Center for Health Statistics. The analysis code and saved results are available in the \href{https://github.com/ehsanx/svyDR-code/releases/tag/v1.0.0}{\texttt{svyDR-code} v1.0.0 release}. Its README is organized by figure, table and worked example.

\section*{Preregistration}
The study design and analyses were not preregistered.

\section*{Acknowledgements}
This work used computational resources provided by Advanced Research Computing at the University of British Columbia.

This research received no specific grant from any funding agency in the public, commercial, or not-for-profit sectors.

\paragraph{AI disclosure.}
During the preparation of this work, the author used Claude (Anthropic; Claude Opus 5.5 and Fable 5.2) and ChatGPT (OpenAI; Astra 6.2 and Sol 6.2) to assist with analysis and simulation code, theoretical proof assessments, and manuscript editing. The author independently verified all outputs and takes full responsibility for the content of the publication.

\section*{Competing interests}
The author declares no competing interests.

\end{document}